\documentclass[lettersize,journal]{IEEEtran}
\usepackage{cite}
\usepackage{amsmath,amssymb,amsfonts}
\usepackage{amsthm}
\theoremstyle{definition}
\newtheorem{proposition}{Proposition}

\usepackage{graphicx}
\usepackage{float}
\usepackage{textcomp}
\usepackage{xcolor}
\usepackage{lmodern}
\usepackage{bm}
\usepackage{booktabs}
\usepackage{multirow}
\usepackage{array}
\usepackage[colorlinks=true,
            linkcolor=black,
            urlcolor=black,
            citecolor=black]{hyperref}

\begin{document}

\title{Collapse of Learned Per-Bin Microphone Array Weighting in Multi-Channel Speech Recognition}

\author{
        Jian~Zhu,~\IEEEmembership{Member,~IEEE},
        Jun~Sun,
        LinYao~Yang,
        Lei~Liu,~\IEEEmembership{Member,~IEEE},\\
        Chang~Tang,~\IEEEmembership{Senior Member,~IEEE},
        and~Li-Rong~Dai$^{\ast}$

\thanks{$^{\ast}$Corresponding author: Li-Rong~Dai (lrdai@ustc.edu.cn).}%
\IEEEcompsocitemizethanks{
    \IEEEcompsocthanksitem Jian Zhu, Jun Sun, and
        LinYao Yang are with Zhejiang Lab, Hangzhou, China.
        E-mail: qijian.zhu@outlook.com
    \IEEEcompsocthanksitem Lei Liu and Li-Rong Dai are with the University of Science and Technology of China, Hefei, China.
    \IEEEcompsocthanksitem Chang Tang is with the Huazhong University of Science and Technology, Wuhan, China.
        E-mail: tangchang@hust.edu.cn
    }
}

\markboth{IEEE TRANSACTIONS ON AUDIO, SPEECH AND LANGUAGE PROCESSING}%
{Zhu \MakeLowercase{\textit{et al.}}: Collapse of Learned Per-Bin Microphone Array Weighting}

\maketitle

\begin{abstract}
Learnable channel weighting can turn a microphone array into the single input of an end-to-end speech recognizer, but it is unclear what such a weighting learns under joint training and whether its gain over a fixed reference channel comes from the learned weights.
We study a weighting that scores every microphone at every time frequency bin from its own log-magnitude with a shared network, and forms a complex sum weighted by a soft per-bin selection, without cross-channel phase or array geometry.
We measure the trained score maps, derive sufficient conditions under which the soft selection becomes a copy of the loudest microphone, describe how a microphone gain moves that choice, and compare the learned weighting with fixed per-bin rules trained from scratch.
On AISHELL-4 and AliMeeting, the trained score maps are provably strictly increasing on the observed log-magnitude range, so the weights collapse to a near one-hot copy of the loudest microphone in each bin; with zero reference bias, a 0.35~dB lead forces the selection weight above 0.997.
A frozen copy of the maximum with no score network reaches a character error rate (CER) comparable to that of the learned weighting, 39.27\% against 39.44\% on AISHELL-4 and 29.86\% against 29.72\% on AliMeeting, well below a matched reference channel (43.62\% and 34.63\%--36.11\%), with no consistent advantage for the learned score across seeds.
The second-largest magnitude and the across-microphone mean also keep most of this gain.
\end{abstract}


\IEEEpeerreviewmaketitle

\section{Introduction}
\begin{figure}[H]
\centering
\includegraphics[width=\columnwidth]{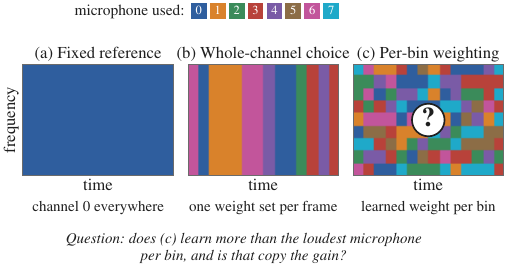}
\caption{Which microphone feeds the recognizer at each time frequency bin (schematic). (a)~A fixed reference channel, here microphone~0, is used everywhere. (b)~Channel selection and reweighting assign one weight set per utterance or per frame. (c)~A per-bin weighting can use a different microphone in every bin. This paper asks what such a weighting learns under joint training, and whether its gain over (a) comes from the learned weights.}
\label{fig:intro}
\end{figure}

\IEEEPARstart{D}{istant} speech recognition in meetings is a challenging problem.
Multi-channel automatic speech recognition (ASR) with a microphone array is an important way to improve it \cite{kumatani2012microphone}, but the recognizer still consumes one feature stream, so the array has to be reduced to that stream first.
For an array of several microphones, the simplest choice is a fixed reference channel, which keeps one microphone for every sample and discards all the others for the whole utterance.
Existing alternatives either estimate a spatial filter that mixes every microphone, or select and reweight whole channels once per utterance or once per frame.
None of these front ends lets the recognizer take, at each time frequency bin, the microphone that is loudest there, and none asks what a finer learnable weighting turns into under joint training.
Fig.~\ref{fig:intro} contrasts the three granularities at which the array can be reduced to one stream.\par
\noindent In Fig.~\ref{fig:intro}(a) every time frequency bin comes from the reference microphone, so the recognizer inherits the distance, reflections, and noise of that one microphone in every bin.
In Fig.~\ref{fig:intro}(b) the choice adapts to the signal, but one decision covers every frequency of a frame or every frame of an utterance, so a microphone that is strong in one band is also used in bands where another microphone is stronger.
In Fig.~\ref{fig:intro}(c) each bin can come from a different microphone, so the input can follow level differences between microphones that change from bin to bin.
This finest granularity raises two questions that the coarser schemes do not.
First, when such a weighting is trained jointly with the recognizer and nothing constrains its form, does it learn a pattern that uses more than level, or does it reduce to a simple rule such as copying the loudest microphone of each bin?
Second, if the per-bin weighting improves on Fig.~\ref{fig:intro}(a), is the improvement due to the learned weights, or would a fixed per-bin rule trained with the same recipe give it as well?

To answer these questions, we study a learnable per-bin microphone weighting placed in front of an end-to-end recognizer.
A two-layer perceptron shared across microphones scores every microphone at every time frequency bin from the log-magnitude of that microphone in that bin, a softmax over the microphones turns the scores into soft selection weights, and the log-Mel of the weighted complex sum is the only input of the recognizer.
The weighting is trained jointly with the recognizer with no sparsity penalty, no hard decision, and no cross-channel feature, so any structure it acquires comes from the recognition loss alone.

We analyze this front end at three levels.
First, we measure the trained score maps and certify, from a bound on the curvature of the perceptron, that they are strictly increasing on the whole observed log-magnitude range.
Second, we derive sufficient conditions under which an increasing score turns the soft selection into a copy of the loudest microphone, bound the distance between the mixture and that copy, and describe how a microphone gain moves the choice.
Third, we compare the learned weighting with a frozen per-bin maximum and with other fixed per-bin rules, each trained from scratch with the same recipe, and use inference-time controls, namely a hard replacement of the soft weights, a margin gate, and channel gains, to locate where the gain over a fixed channel comes from.

On AISHELL-4 and AliMeeting, the learned weights collapse to a near one-hot copy of the loudest microphone in each bin.
The frozen maximum, which has no score network, reaches a character error rate (CER) comparable to that of the learned weighting, 39.27\% against 39.44\% on AISHELL-4 and 29.86\% against 29.72\% on AliMeeting, both several points below a matched reference channel, and the learned score shows no consistent advantage over it across seeds; we report this as comparable performance, not as a tested equivalence.
Most of the gain removed by a margin gate sits in bins whose two strongest microphones are within 2~dB of each other, the gain does not grow with the utterance-level lead of one microphone, and the second-largest magnitude and the across-microphone mean keep most of it.
Matched Souden MVDR runs on both corpora are reported as context, not as a ranking of beamforming against selection.

The contributions of this paper are as follows:
\begin{itemize}
\item We certify that the trained score maps are strictly increasing on the observed log-magnitude range of both corpora, and show that the per-bin weighting therefore collapses to cross-channel max pooling of the STFT magnitude.
\item We give two sufficient conditions for this collapse and one proposition on gain sensitivity, with quantities that can be checked on the trained networks: with zero reference bias a lead of 0.35~dB forces the selection weight above 0.997, and a channel gain moves the decision boundary to \(a_i|X_i|=a_j|X_j|\).
\item We show with matched training that a frozen maximum without a score network reaches the error of the learned weighting and that other fixed per-bin rules keep most of the gain, and we separate the effect of a changed microphone choice from that of the copied level.
\end{itemize}

The rest of the paper is organized as follows.
Section~\ref{sec:related} reviews beamforming, channel selection, and cross-channel pooling.
Section~\ref{sec:method} defines the learned weighting and the frozen maximum and states the three propositions.
Section~\ref{sec:exp} checks the propositions on the trained networks and compares the front ends, and Section~\ref{sec:limits} lists what the experiments do not establish.

\section{Related Work}
\begin{figure*}[t]
\centering
\includegraphics[width=\textwidth]{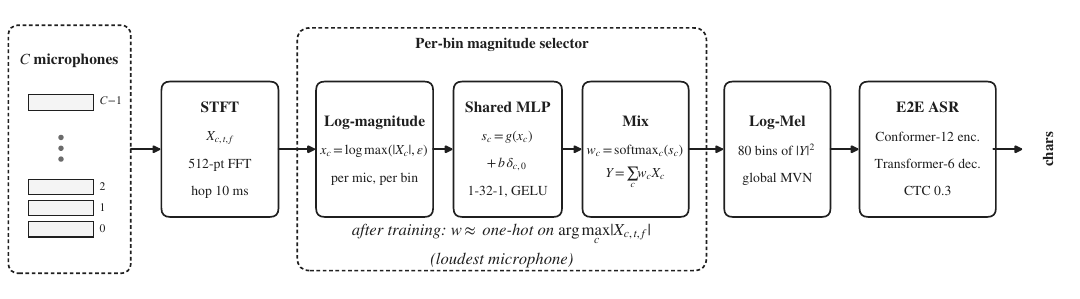}
\caption{Learned per-bin weighting for an array of \(C\) microphones, indexed \(0,\dots,C-1\). Each microphone is transformed by an STFT. A two-layer perceptron \(g\), shared by all microphones, scores each microphone from the log-magnitude of that microphone, and a reference bias \(b\) is added on channel~0 only. A soft selection over microphones, implemented with a softmax, weights a complex sum \(Y\), whose log-Mel is the only input of a recognizer with a Conformer encoder and a Transformer decoder. The score uses no phase difference and no array geometry. After joint training the weights are close to a one-hot vector on the loudest microphone of each bin.}
\label{fig:system}
\end{figure*}
\label{sec:related}
\subsection{Beamforming front ends}
A beamformer estimates a spatial filter and applies it to all microphones.
In meeting transcription, delay-and-sum beamforming with an automatically chosen reference channel is a common front end \cite{anguera2007acoustic}.
Mask-based minimum-variance distortionless response (MVDR) beamforming estimates the filter from a predicted speech mask \cite{heymann2016neural,erdogan2016improved}, and the filter can be trained jointly with the recognizer \cite{heymann2017beamnet,ochiai2017multichannel,ochiai2017unified}.
Neural front ends can also predict the filter itself, in the frequency domain \cite{xiao2016deep} or on the raw waveform \cite{li2016neural,sainath2017multichannel}.
The Souden form computes the filter from the speech and noise covariances without an explicit steering vector \cite{souden2010optimal}.
A beamformer commits to one spatial filter before the character decision and mixes every microphone at every bin.

\subsection{Channel selection and reweighting}
A second line of work selects or reweights whole channels.
Wolf and Nadeu rank channels by signal or decoder measures and keep one channel for the utterance \cite{wolf2014channel}.
PickNet chooses, at each frame, the device nearest the active speaker from a short spectral patch and cross-channel convolution \cite{yoshioka2022picknet}.
In end-to-end recognizers, channel attention scores each channel at each frame and forms a weighted sum of channel features \cite{braun2018multichannel}, and stream attention weights distributed arrays by predicted recognition reliability \cite{wang2018stream}.
Chen and Zhang replace the softmax of a stream attention over channels by a scaled sparsemax \cite{martins2016softmax} that sets the weights of very noisy channels to zero \cite{chen2021scaling}.
Mu \emph{et al.} select a device subset per utterance with attention, then add inter-channel phase features and fuse the streams \cite{mu2024channel}.
These weights are given to whole channels, once per utterance or once per frame, and where they are sparse, the sparsity is designed into the operator or the objective.

\subsection{Cross-channel max pooling}
Swietojanski \emph{et al.} apply the same convolutional filters to every channel of a hybrid acoustic model and max-pool the filter activations across channels \cite{swietojanski2014cnn}.
Their maximum acts on learned hidden activations inside the network, not on one microphone spectrum placed in front of the log-Mel.
A per-bin choice is also related to the observation that speech energy is sparse in the time frequency plane, so that one source dominates most bins of a mixture \cite{rickard2002approximate}; here the choice is between microphones that record the same mixture, not between sources.
In the present paper the maximum is not designed in: it is what an unconstrained soft selection becomes after joint training, and the question is why, and whether it carries the gain.

\section{Method}
\label{sec:method}
This section describes the front end that reduces a microphone array to the single feature stream of the recognizer, and the analysis tools used to interpret it.
Section~\ref{sec:learned} defines the learned per-bin weighting: every microphone is scored at every time frequency bin from its own log-magnitude by a network shared across microphones, the scores are turned into a soft selection over the microphones, and the selected spectra are summed.
Section~\ref{sec:frozen} defines the frozen per-bin maximum, a fixed rule with no score parameters that copies the loudest microphone of each bin and therefore equals cross-channel max pooling of the STFT magnitude.
Section~\ref{sec:theory} connects the two: it gives sufficient conditions under which the learned weighting reduces to the frozen maximum, bounds the distance between the soft mixture and that copy, and describes how a microphone gain changes the selection and the level of the copy.
Both front ends feed the same recognizer and are trained with it from scratch, so they differ only in how the microphones are combined.
\subsection{Learned per-bin weighting}
\label{sec:learned}
Fig.~\ref{fig:system} shows the front end.
Each microphone is transformed by an STFT, a perceptron shared by all microphones scores each microphone at each bin from its own log-magnitude, a soft selection over the microphones weights a complex sum, and the log-Mel of that sum is the only input of the recognizer.

Let \(X_{c,t,f}\) be the short-time Fourier transform (STFT) of microphone \(c\in\{0,\dots,C-1\}\) of a \(C\)-microphone array at frame \(t\) and bin \(f\).
The score of a microphone uses only its own log-magnitude:
\begin{align}
x_{c,t,f} &= \log\max\!\left(|X_{c,t,f}|,\,\epsilon\right), \label{eq:x}\\
s_{c,t,f} &= g_\theta(x_{c,t,f}) + b\,\delta_{c,0}, \label{eq:s}\\
w_{c,t,f} &= \frac{\exp(s_{c,t,f}/\tau)}{\sum_{j=0}^{C-1}\exp(s_{j,t,f}/\tau)}, \label{eq:w}\\
Y_{t,f} &= \sum_{c=0}^{C-1} w_{c,t,f}\, X_{c,t,f}, \label{eq:Y}
\end{align}
where \(\epsilon=10^{-6}\), \(\delta_{c,0}\) is the Kronecker delta, equal to one for the reference microphone \(c=0\) and zero otherwise, and \(\tau\) is a temperature.
Equation \eqref{eq:w} treats the \(C\) microphones of a bin as the classes of a classification problem and implements a soft selection among them with a softmax: the selection weights \(w_{c,t,f}\) are nonnegative and sum to one over \(c\), and the hard decision of this classifier is \(\arg\max_c s_{c,t,f}\).
The map \(g_\theta\) is a linear layer from 1 to 32 units, a GELU, and a linear layer back to one unit.
The same \(g_\theta\) is applied to every microphone and every bin.
Its last linear layer, including the bias, is initialized at zero, and \(b\) is initialized at 0 with \(\tau=1\), so the initial weights are uniform, \(1/C\) on each microphone.
The scalar \(b\) is a reference bias on channel~0; it is either learned or frozen at zero.
The log-Mel of \(|Y_{t,f}|^{2}\) is the only input to the recognizer, and the weighting is trained jointly with it.

The weights in \eqref{eq:w} are nonnegative and real, so the weighting cannot apply the phase compensation of a beamformer.
The complex sum \eqref{eq:Y} can still interfere while more than one weight is non-negligible.

\subsection{Frozen per-bin maximum}
\label{sec:frozen}
The \emph{frozen maximum} replaces \eqref{eq:w} by a one-hot vector on \(\arg\max_c x_{c,t,f}\) and has no score parameters.
A one-hot copy of the loudest microphone \(k\) gives \(Y_{t,f}=X_{k,t,f}\) and hence
\begin{equation}
|Y_{t,f}| = \max_{c}\,|X_{c,t,f}|,
\label{eq:maxpool}
\end{equation}
except for bins in which every microphone is below \(\epsilon\).
The frozen maximum is therefore cross-channel max pooling of the STFT magnitude, bin by bin.
Because the log-Mel is computed from \(|Y_{t,f}|^2\), the phase of \(Y\), which is the phase of the selected microphone, never reaches the recognizer.
Section~\ref{sec:theory} shows when the learned weighting reduces to this rule.

\subsection{Sufficient conditions for the collapse}
\label{sec:theory}
In this subsection, we give three propositions that explain the collapse measured in Section~\ref{sec:exp}.
The first two are sufficient conditions for the collapse and the third describes the effect of a microphone gain; Section~\ref{sec:weights} checks each of them on the log-magnitudes that actually occur, and none of them is a statement about the character error.
Drop the time and frequency indices, so that \eqref{eq:x}--\eqref{eq:Y} read
\begin{equation}
\begin{gathered}
x_c=\log\max(|X_c|,\epsilon),\qquad s_c=g(x_c)+b\,\delta_{c,0},\\
w_c=\frac{e^{s_c}}{\sum_{j}e^{s_j}},
\end{gathered}
\label{eq:compact}
\end{equation}
with \(Y=\sum_c w_cX_c\) and \(\tau=1\), as in Section~\ref{sec:method}.
With \(\tau\ne 1\), every score gap below is divided by \(\tau\).
Nothing in the architecture forces \(g\) to be increasing: a map made of an affine layer, a GELU, and an affine layer can rise on one interval and fall on another.
Whether it is increasing is therefore a property of the trained parameters, and Section~\ref{sec:weights} measures it.
Because \(g\) has one hidden layer, that property can be certified on a whole bounded interval from finitely many evaluations, not only at sampled points.
Write \(g(x)=\sum_{n=1}^{32} v_n\,\mathrm{GELU}(u_n x+\beta_n)+d\), with hidden unit \(n\).
Then \(g'(x)=\sum_n v_nu_n\,\mathrm{GELU}'(u_nx+\beta_n)\) and \(|g''(x)|\le\sum_n |v_n|u_n^2\,|\mathrm{GELU}''(u_nx+\beta_n)|\), where \(\mathrm{GELU}''(z)=\varphi(z)(2-z^2)\) and \(\varphi\) is the standard normal density, so \(|\mathrm{GELU}''|\le 2\varphi(0)\approx 0.80\).
If \(|g''|\le L\) on a cell \([a,a+h]\), then every point of the cell satisfies
\begin{equation}
g'(x)\ \ge\ \tfrac12\bigl(g'(a)+g'(a+h)\bigr)-\tfrac12 Lh.
\label{eq:cert}
\end{equation}
A grid whose cells all give a positive right side of \eqref{eq:cert} therefore proves that \(g\) is strictly increasing on the union of the cells, and the smallest right side is a certified lower bound \(m\) on \(g'\) there.
The propositions take an increasing \(g\) as given; they do not explain why training finds one.
At initialization \(g\) is constant, because its last layer is zero, and the weights are uniform.

\subsubsection{Monotonicity-induced selection equivalence}
\begin{proposition}
\label{prop:mono}
Let \(b=0\), and let \(g\) be strictly increasing on an interval \(I\) that contains every \(x_c\).
Then for any two microphones, \(s_i>s_j\) if and only if \(\max(|X_i|,\epsilon)>\max(|X_j|,\epsilon)\).
In particular, if the loudest microphone \(k\) is unique and \(|X_k|>\epsilon\), it is the unique maximizer of the score.
\end{proposition}

\begin{proof}
With \(b=0\), \(s_c=g(x_c)\).
Because \(g\) is strictly increasing on \(I\), \(g(x_i)>g(x_j)\) exactly when \(x_i>x_j\).
Because the logarithm is strictly increasing, \(x_i>x_j\) exactly when \(\max(|X_i|,\epsilon)>\max(|X_j|,\epsilon)\).
If \(|X_k|>\epsilon\) and \(|X_k|>|X_j|\) for every \(j\neq k\), then \(\max(|X_k|,\epsilon)>\max(|X_j|,\epsilon)\) for every \(j\neq k\).
\end{proof}

The floor \(\epsilon\) matters only for bins in which several microphones are below \(10^{-6}\) in magnitude, where they tie.

Proposition~\ref{prop:mono} applies exactly only at \(b=0\), that is, when the reference bias is frozen at zero; a nonzero learned bias falls outside it.
The reference bias changes the equivalence in a way that can be written exactly.
Channel~0 is the unique winner when
\begin{equation}
b > g(x_k)-g(x_0)\qquad\text{for every }k\neq 0.
\label{eq:bias}
\end{equation}
If instead some other microphone satisfies \(g(x_k)>g(x_0)+b\), that microphone outscores the reference.
A positive \(b\) can therefore make a quieter channel~0 win, and a negative \(b\) can take a win away from a channel~0 that is only slightly louder.
Where \(g'\ge m>0\), the mean value theorem gives \(g(x_k)-g(x_0)=g'(\xi)(x_k-x_0)\) for some \(\xi\) between the two inputs.
A bias of size \(|b|\) can thus change the winner only when the log-magnitude margin between channel~0 and the loudest other microphone is below \(|b|/m\).
When \(|b|/m\) is small, a learned bias therefore reorders only near ties; it does not turn the rule into a different function of the \(C\) magnitudes.

\subsubsection{Concentration of the selection weights and the copy error}
The selector does not emit an argmax.
It emits the weights in \eqref{eq:compact}.
The next proposition says when those weights are nevertheless a copy of one microphone, and how far the mixture can then be from that copy.

\begin{proposition}
\label{prop:soft}
Let \(\Delta=\min_{j\neq k}(s_k-s_j)>0\) be the minimum score margin of microphone \(k\), so that \(s_k-s_j\ge\Delta\) for every \(j\neq k\).
Then
\begin{equation}
w_k \ge \frac{1}{1+(C-1)e^{-\Delta}}.
\label{eq:wbound}
\end{equation}
Suppose further that \(g'\ge m>0\) between \(x_k\) and each \(x_j\), and that \(x_k-x_j\ge\eta\) for all \(j\neq k\).
Then \(\Delta\ge m\eta-|b|\), and with \(b=0\) the bound reads
\begin{equation}
w_k \ge \frac{1}{1+(C-1)e^{-m\eta}}.
\label{eq:wbound2}
\end{equation}
Finally, let \(A=\max_c |X_c|\) be the largest magnitude in the bin.
Then
\begin{equation}
\frac{|Y-X_k|}{A} \le 2\,(1-w_k)
\le \frac{2(C-1)\,e^{-\Delta}}{1+(C-1)e^{-\Delta}}.
\label{eq:copy}
\end{equation}
\end{proposition}

\begin{proof}
Divide the numerator and the denominator of \(w_k\) by \(e^{s_k}\):
\[
w_k=\frac{1}{1+\sum_{j\neq k} e^{s_j-s_k}}\ge\frac{1}{1+(C-1)e^{-\Delta}},
\]
since each of the \(C-1\) terms is at most \(e^{-\Delta}\).
For the second claim, the mean value theorem gives \(g(x_k)-g(x_j)=g'(\xi_{kj})(x_k-x_j)\ge m\eta\).
The bias is added to one microphone only, so it changes any score difference by at most \(|b|\), and \(s_k-s_j\ge m\eta-|b|\).
For the copy error, \(\sum_c w_c=1\) gives
\[
Y-X_k=\sum_{c\neq k} w_c(X_c-X_k).
\]
The triangle inequality and \(|X_c-X_k|\le |X_c|+|X_k|\le 2A\) give \(|Y-X_k|\le 2A\sum_{c\neq k}w_c=2A(1-w_k)\).
Substituting \eqref{eq:wbound} gives the second inequality in \eqref{eq:copy}.
\end{proof}

For a large minimum score margin the copy-error bound is approximately \(2(C-1)e^{-\Delta}\), so
\[
\frac{|Y-X_k|}{A}=O(e^{-\Delta}).
\]
The relative complex-spectrum error therefore decays exponentially in \(\Delta\).
As \(w_k\to 1\), the same bound gives \(|Y-X_k|/A\to 0\): the weighted sum approaches a copy of one microphone relative to the largest magnitude in the bin.
The distance is in the STFT domain.
It is not a waveform error, not a log-Mel error, and not a character-error bound.

Equation \eqref{eq:wbound2} is a sufficient condition for concentrated selection weights, not a statement that every bin has a large lead.
Its numerical content is how small the lead \(\eta\) may be for a given slope bound \(m\).
That bound must be the smallest slope on the interval in use, not the mean slope, because the inequality must hold at every point between \(x_j\) and \(x_k\).
The same bound also caps the entropy of a bin: if \(w_k\ge 1-\rho\) with \(\rho\le (C-1)/C\), the entropy is largest when the remaining mass \(\rho\) is spread evenly over the other \(C-1\) microphones, so it is at most \(-(1-\rho)\ln(1-\rho)-\rho\ln(\rho/(C-1))\), against \(\ln C\) for uniform weights.

The recognizer maps the log-Mel of \(|Y|^2\) to characters through a nonlinear network, so a small \(|Y-X_k|/A\) does not give a bound on the character error, and equal microphone choices need not give equal character error.

\subsubsection{Gain sensitivity of magnitude-based selection}
\begin{proposition}
\label{prop:gain}
Let \(X'_c=a_c X_c\) with \(a_c>0\), let \(b=0\), and let \(g\) be strictly increasing on an interval containing every \(\log\max(a_c|X_c|,\epsilon)\).
Then the scores of the scaled spectra order the microphones by \(\max(a_c|X_c|,\epsilon)\).
If \(a_c=a\) for every channel and every \(a|X_c|\) exceeds \(\epsilon\), the score maximizer is unchanged.
\end{proposition}

\begin{proof}
The gain replaces \(x_c\) by \(x'_c=\log\max(a_c|X_c|,\epsilon)\).
By Proposition~\ref{prop:mono} applied to the scaled spectra, the scores are ordered as the values \(\max(a_c|X_c|,\epsilon)\).
If \(a_c=a\) and every \(a|X_c|>\epsilon\), then \(a|X_i|>a|X_j|\) exactly when \(|X_i|>|X_j|\).
\end{proof}

Away from the magnitude floor, the boundary between two microphones is the level contour \(a_i|X_i|=a_j|X_j|\), set by the gains and not by the learned parameters.
A gain on microphone \(i\) moves that contour by \(20\log_{10}a_i\)~dB.
For a gain of four, which is 12.04~dB, the boosted microphone wins every bin in which its original magnitude is within 12~dB of the maximum.

The proposition is about the argmax only.
Table~\ref{tab:gain} lists what else a gain changes.
A common factor preserves the selected microphone and still changes the signal that reaches the encoder: even if every weight stayed the same, \(Y\) would be multiplied by \(a\), and the log-Mel of \(|Y|^2\) would shift by \(2\log a\), which is \(2\ln 4\approx 2.77\)~nat for \(a=4\).
A mean and variance estimated on the training set do not remove a shift that appears only at test time.
A common factor can also change the score gaps, because a nonlinear \(g\) does not turn equal input shifts into equal score shifts; preserving the hard decision is weaker than preserving the selection weights.

\begin{table}[t]
\centering
\caption{What a positive gain does under Proposition~\ref{prop:gain}. ``May change'' means the proposition does not keep the quantity fixed.}
\label{tab:gain}
\begin{tabular}{lccc}
\toprule
Gain & Selected mic & Score gaps & Level of \(Y\) \\
\midrule
Common factor \(a\) & unchanged & may change & scaled by \(a\) \\
Unequal factors \(a_c\) & may change & may change & may change \\
\bottomrule
\end{tabular}
\end{table}

The two effects can be separated.
A \emph{selection-only} gain changes the magnitudes that enter the choice and leaves the copied spectrum \(X_c\) unscaled.
For a learned score this adds \(\log a_c\) to \(x_c\) inside \(g\).
For a frozen maximum there is no score: the same shift is applied to the magnitudes that form the argmax.
A strictly increasing \(g\) with \(b=0\) then orders microphones by \(a_c\max(|X_c|,\epsilon)\), which differs from the ordering by \(\max(a_c|X_c|,\epsilon)\) only in bins near the floor \(\epsilon\).
With a learned reference bias the two rankings can still differ where the bias is large enough to reorder a near tie.
The selection-only gain therefore reproduces the change of microphone of a full gain without its change of level when \(b=0\).
Comparing the two splits a one-microphone gain into a selection part and a level part.
Any such split belongs to one trained model and one gain; it is not an identity that every gain must obey.
Proposition~\ref{prop:gain} moves the decision boundary; it does not determine whether the character error rises or falls.

\subsubsection{Scope of the propositions}
Read as a chain, the propositions give the mechanism.
If the shared score is strictly increasing on the range in use, then with \(b=0\) the loudest microphone holds the largest score, and a learned bias reorders only bins in which channel~0 and the loudest other microphone differ by less than \(|b|/m\) in log-magnitude.
A lead \(\eta\) then gives a score margin of at least \(m\eta-|b|\), which forces the selection weight of the loudest microphone toward one at the rate of \eqref{eq:wbound}.
The mixture is then within \(2(1-w_k)\) of a raw copy, relative to the largest magnitude in the bin, and that relative spectrum error decays as \(O(e^{-\Delta})\).
A channel-dependent gain moves the contour on which the choice changes.
When \(b=0\), a common gain does not move the selected microphone, but it still rescales the copy.
Section~\ref{sec:exp} tests each piece: the slope of \(g\), the agreement with the loudest microphone, the entropy and the largest weight, a frozen argmax trained from the start, the replacement of the soft weights at inference, and the common, one-channel, and selection-only gains.

The propositions do not support four further claims.
Monotonicity is a property of trained parameters on a given interval, not of the perceptron class.
The weight bound is conditional on a score gap, so a bin whose lead is small compared with \(1/m\) can still be a soft mixture.
Agreement of the selected microphone does not imply agreement of the character error.
A gain that changes the selected microphone, or one that only changes the level of \(Y\), has no predicted sign for the change in character error.

\section{Experiments}
\label{sec:exp}
\subsection{Experimental setup}
Our experiments use two eight-channel meeting corpora recorded at 16~kHz, AISHELL-4 \cite{fu2021aishell4} and AliMeeting \cite{yu2022m2met}, so \(C=8\) in all experiments.
AISHELL-4 is scored on all 4{,}224 test utterances after non-linguistic tags are removed, over 102{,}668 characters.
For AliMeeting we use the far-field array.
Tags and punctuation are removed, and an utterance is dropped when fewer than two characters remain or the segment is shorter than 0.5~s.
After that filter the training audio is the full far-field release, 209 meetings and 135.84 hours, down from 140.57 hours before the filter.
The official evaluation set is used as the development set, and the test set has 12{,}752 utterances and 205{,}794 characters.
AliMeeting serves as a second corpus on which we check the same selection; it does not show that the collapse is universal.

\begin{table}[t]
\centering
\caption{Acoustic feature and model structure, shared by all front ends and both corpora.}
\label{tab:setup}
\setlength{\tabcolsep}{4pt}
\begin{tabular}{@{}lp{0.74\columnwidth}@{}}
\toprule
Feature & 80-dim log-Mel of \(|Y|^2\), global mean and variance \\
STFT & 512-point FFT, 400-sample window, 160-sample hop \\
Augmentation & SpecAugment \cite{park2019specaugment}, frequency mask \(\le\) 10 bins \\
Encoder & Conformer \cite{gulati2020conformer}, 12 blocks, dimension 256 \\
Decoder & Transformer, 6 blocks \\
Loss & CTC and attention \cite{watanabe2017hybrid}, CTC weight 0.3 \\
Optimizer & Adam, Noam schedule, 25{,}000 warmup steps \\
Training & 50 epochs, batch budget \(4\times 10^{6}\) \\
Model & average of the 10 checkpoints of highest validation accuracy \\
Decoding & beam size 10, CTC weight 0.3 \\
\bottomrule
\end{tabular}
\end{table}

The feature and model structure are described in Table~\ref{tab:setup}.
In the training phase, the front end and the recognizer are trained jointly from scratch, and the normalization statistics are estimated on the training set of each run.
The connectionist temporal classification (CTC) weight is the same in training and decoding.
The ten checkpoints are chosen by validation accuracy rather than by validation CER.
Test CER is the character edit distance on the test utterances of each corpus after the normalization above.
The recipe is implemented in ESPnet \cite{watanabe2018espnet}.
As an implementation check, the log-Mel of the frozen maximum and the log-Mel of \(\max_c|X_c|^2\) agree to \(2.4\times 10^{-7}\).

On AISHELL-4 the learned selector has six runs, three with a learned reference bias and three with the bias frozen at zero, the frozen maximum has three seeds, and the reference channel has one run.
On AliMeeting the learned selector, the frozen-bias selector, the frozen maximum, and the reference channel have three seeds each, and one reference seed did not converge.
The second-largest, mean, random, and log-Mel maximum rules are trained on both corpora; on AliMeeting each of those four rules has two seeds.
The matched Souden MVDR has three seeds on each corpus.
The other fixed channels, the phase scorer, the training trace, the replacement of soft weights at inference, the margin gate, the utterance-level lead, the gain split, the single-factor changes, and the room split are measured on AISHELL-4 only.

\subsection{Baselines and analysis controls}
\label{sec:mvdr}
We compare the learned weighting with three kinds of baselines.
The first is a reference-channel recognizer that always uses microphone~0 and is trained with the same recipe; on AISHELL-4 we also train fixed channels 7, 2, 6, 5, and 4.
The second is a set of fixed per-bin rules, each trained from the start as its own front end with the same recipe.
Besides the frozen maximum of Section~\ref{sec:frozen}, four rules change one element of it.
The \emph{second-largest} rule sets the power to the second-largest \(|X_c|^2\) at that bin and discards phase; it does not copy the complex spectrum of the second-loudest microphone.
The \emph{mean} rule sets the power to the square of the average magnitude across microphones, not to the average of the complex spectra.
The \emph{random} rule draws a microphone independently at each bin, with a new draw on every training step and a generator seeded at 0 at evaluation.
The \emph{log-Mel maximum} computes a log-Mel of the power of each microphone and then takes the maximum over microphones, rather than the maximum at the STFT bin.
The third is mask-based MVDR under the same recipe as Table~\ref{tab:setup}, changing only the front end.
A three-layer bidirectional LSTM with projection (300 units, projection 320) predicts a speech and a noise mask from the eight-channel STFT, starts from the PyTorch default initialization, and is trained from scratch with the recognizer.
The beam is not detached, so the recognizer loss reaches the mask network through the beamformer.
The beamformer uses the Souden form \cite{souden2010optimal} with reference channel~0 and diagonal loading \(10^{-3}\), which builds the filter from the speech and noise covariances without estimating a relative transfer function, and a single log-Mel stream of its output feeds the Conformer.
Table~\ref{tab:main} reports three matched Souden seeds on each corpus.

Two further controls are used in the analysis.
The \emph{phase scorer} is a variant of the learned weighting that appends the real and imaginary parts of
\(q_{c,t,f}=X_{c,t,f}\overline{X_{0,t,f}}/\max(|X_{c,t,f}\overline{X_{0,t,f}}|,10^{-6})\)
to the input of \(g_\theta\), and is trained with the same recipe.
A \emph{margin gate} of \(D\)~dB is applied at inference to a trained frozen-maximum recognizer: it keeps the one-hot only where the loudest microphone leads the second by at least \(D\)~dB, and copies channel~0 elsewhere.

\subsection{Main results}
\label{sec:main}
\begin{table}[t]
\centering
\caption{Test CER (\%) on AISHELL-4 (tags removed) and AliMeeting. Seeds are separated by commas. AliMeeting reference: the two seeds that converged.}
\label{tab:main}
\setlength{\tabcolsep}{3pt}
\begin{tabular}{@{}lll@{}}
\toprule
Front end & AISHELL-4 & AliMeeting \\
\midrule
Reference channel 0 & 43.62 & 36.11, 34.63 \\
Learned, learned bias & 39.01, 40.51, 38.98 & 30.08, 29.78, 29.29 \\
Learned, bias fixed at 0 & 38.87, 39.85, 39.43 & 32.51, 29.16, 29.79 \\
Frozen maximum & 39.58, 39.60, 38.63 & 31.49, 29.45, 28.64 \\
\midrule
Second-largest magnitude & 39.22, 39.72 & 31.85, 29.08 \\
Mean magnitude & 39.36, 40.35 & 32.48, 30.60 \\
Random microphone & 40.78 & 32.31, 31.87 \\
Maximum after log-Mel & 41.15 & 31.80, 29.67 \\
\midrule
Souden MVDR, matched & 43.28, 36.83, 44.82 & 32.96, 36.70, 34.10 \\
\bottomrule
\end{tabular}
\end{table}

\begin{figure*}[t]
\centering
\includegraphics[width=\textwidth]{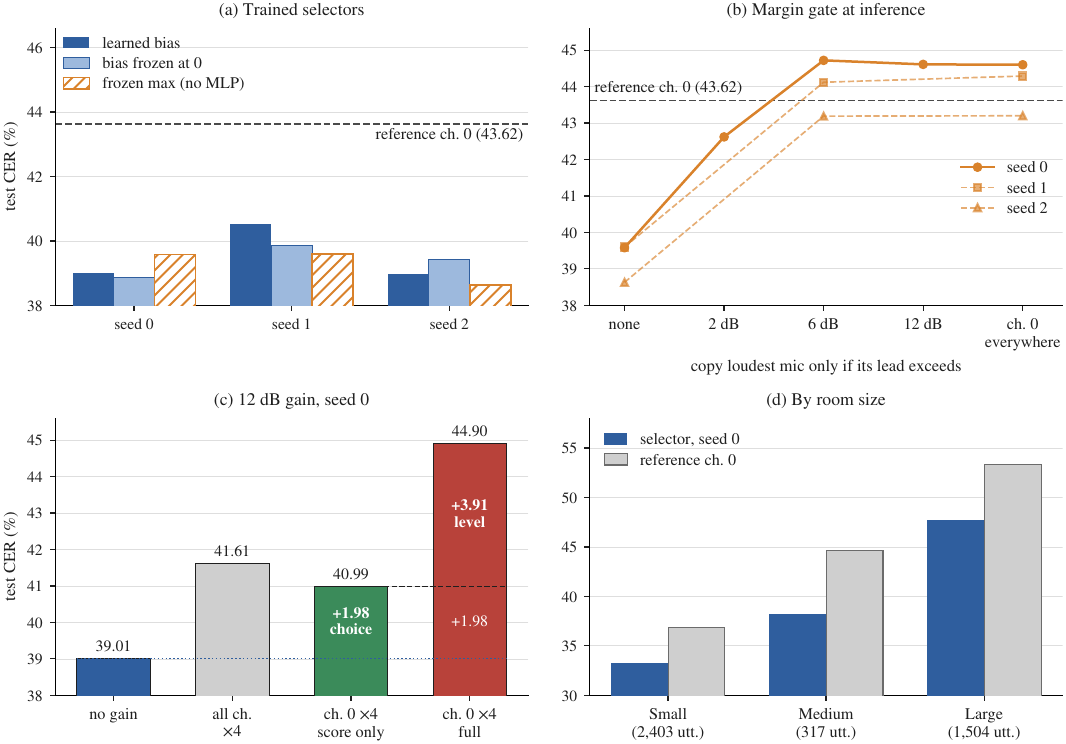}
\caption{AISHELL-4 test CER after tag removal. Dashed line: matched reference channel~0 (43.62\%). (a)~Nine trained front ends: per-bin selectors with a learned reference bias, with the bias frozen at zero, and the frozen per-bin maximum trained with no score network. (b)~Margin gate applied at inference to the frozen-maximum recognizers: the loudest microphone is copied only where it leads the second by more than the threshold, otherwise channel~0 is copied; the last point copies channel~0 at every bin. Seed~0 was decoded at every threshold, seeds~1 and~2 at 0 and 6~dB and with channel~0 everywhere. (c)~A gain of four (12~dB) on the seed-0 learned selector: on all channels, on channel~0 in the selection only, and on the channel-0 spectrum. (d)~Seed-0 selector and reference channel by room size. Vertical axes do not start at zero.}
\label{fig:results}
\end{figure*}

Table~\ref{tab:main} lists the test CER of all front ends on both corpora, and Fig.~\ref{fig:results}(a) plots the AISHELL-4 runs.
From the table, we see the following.

(i) On both corpora, the learned weighting and the frozen maximum sit several points below a fixed reference channel.
On AISHELL-4 the six learned runs span 38.87\%--40.51\%, with mean 39.44\%; the three learned-bias runs have mean 39.50\% and sample standard deviation 0.88, and the three frozen-bias runs have 39.38\% and 0.50.
The reference channel, a single run, scores 43.62\%, and the five other fixed channels, one run each, score 43.68\%--44.17\%, so six single-channel runs span about half a point, against four points between the fixed channels and the selectors.
Resampling the 4{,}224 test utterances 10{,}000 times in a paired bootstrap \cite{bisani2004bootstrap}, the 95\% intervals of the learned-bias runs against the reference are \(-4.95\) to \(-4.27\), \(-3.46\) to \(-2.76\), and \(-4.99\) to \(-4.29\) points, and those of the three frozen-bias and three frozen-maximum runs lie between \(-5.34\) and \(-3.42\).
On AliMeeting two reference channels converged, at 36.11\% and 34.63\%.
The third reference seed did not converge: its validation accuracy stayed near 0.30 from epoch~8, so it is excluded from the comparisons of converged runs.
Its test CER, reported only to describe that failed run and not used to decide the exclusion, is 515.74\%.
The learned selectors average 29.72\% with sample standard deviation 0.40, the frozen-bias selectors 30.49\% with 1.78, and the frozen maxima 29.86\% with 1.47.
The frozen-bias seeds are 32.51\%, 29.16\%, and 29.79\%: seed~0 sits above the learned-bias and frozen-maximum ranges, while seeds~1 and~2 fall inside them.
Resampling the 12{,}752 test utterances 10{,}000 times, the matched pairs against a trained reference are \(-6.03\) \((-6.37,-5.70)\) and \(-5.33\) \((-5.66,-4.99)\) for the learned selectors and \(-4.63\) \((-4.97,-4.29)\) and \(-5.98\) \((-6.32,-5.64)\) for the frozen maxima.
The three frozen-bias runs against the same references are \(-3.61\) \((-3.98,-3.23)\), \(-6.96\) \((-7.28,-6.65)\) versus the seed-0 reference, and \(-4.84\) \((-5.16,-4.51)\) versus the seed-2 reference.
Seed~1 has no converged reference, so those two models are compared with the seed-0 reference, at \(-6.33\) \((-6.66,-6.01)\) and \(-6.67\) \((-7.00,-6.35)\).
These intervals measure test-set uncertainty for fixed trained models, not variation across training seeds.

(ii) The learned score network has no consistent advantage over the fixed rule.
On AISHELL-4 the frozen maxima average 39.27\% with sample standard deviation 0.55, inside the six-run range, and their matched-seed differences from the learned selector are \(+0.57\) \((+0.26,+0.88)\), \(-0.91\) \((-1.23,-0.60)\), and \(-0.35\) \((-0.66,-0.03)\) points.
On AliMeeting the frozen maximum minus the learned selector is \(+1.40\) \((+1.16,+1.65)\), \(-0.34\) \((-0.56,-0.11)\), and \(-0.65\) \((-0.86,-0.44)\).
The frozen-bias selector minus the learned selector of the same seed is \(+2.42\) \((+2.13,+2.71)\), \(-0.63\) \((-0.85,-0.41)\), and \(+0.50\) \((+0.28,+0.71)\).
On both corpora each paired interval excludes zero and the sign changes with the seed.
Each such interval detects a difference between the two trained models of that seed on that test set.
It is not a comparison of the two methods across seeds, and it is not an equivalence test: no equivalence margin was set in advance.

(iii) Other fixed per-bin rules keep most of the gain over a fixed channel.
On AISHELL-4 the second-largest magnitude scores 39.22\% and 39.72\%, on the edge of the frozen-maximum range 38.63\%--39.60\%, and the mean scores 39.36\% and 40.35\%, at most 0.75 points above that range.
Drawing the microphone at random in each bin, which changes the microphone without using level, and pooling at Mel resolution rather than at the STFT bin keep a smaller part of the gain; on AISHELL-4 those two are single runs, and on AliMeeting each has two seeds.
On AliMeeting the second-largest magnitude scores 31.85\% and 29.08\%, and the mean 32.48\% and 30.60\%; both sit below the two converged references and their ranges overlap the frozen maxima 28.64\%--31.49\%.
Against the seed-0 reference the seed-0 runs are \(-4.26\) \((-4.61,-3.91)\) and \(-3.64\) \((-3.99,-3.30)\) points, and the seed-1 runs \(-7.03\) \((-7.35,-6.71)\) and \(-5.52\) \((-5.84,-5.20)\).
Against the seed-0 frozen maximum the seed-0 second-largest and mean are \(+0.36\) \((+0.10,+0.62)\) and \(+0.99\) \((+0.73,+1.24)\), while the seed-1 runs are \(-2.41\) \((-2.70,-2.12)\) and \(-0.89\) \((-1.16,-0.62)\).
The random and log-Mel maximum rules score 32.31\%, 31.87\% and 31.80\%, 29.67\%, still several points below the two converged references; their means are 32.09\% and 30.74\%, above the frozen-maximum mean 29.86\%.
Against the seed-0 reference the seed-0 random and Mel-max runs are \(-3.80\) \((-4.14,-3.48)\) and \(-4.31\) \((-4.66,-3.97)\), and the seed-1 runs \(-4.25\) \((-4.56,-3.94)\) and \(-6.44\) \((-6.78,-6.11)\).
Against the seed-0 frozen maximum they are \(+0.82\) \((+0.54,+1.10)\) and \(+0.31\) \((+0.06,+0.56)\) for seed~0, and \(+0.38\) \((+0.08,+0.67)\) and \(-1.82\) \((-2.09,-1.55)\) for seed~1.
With two seeds each, the order of these four fixed rules relative to the frozen maximum still changes with the seed on that corpus.
On both corpora, copying the single loudest microphone is one way to obtain the improvement over a fixed channel, not the only way.

(iv) The matched Souden MVDR runs do not rank beamforming against selection.
They finished on three seeds on AISHELL-4, with mean 41.64\% and sample standard deviation 4.24, and on three seeds on AliMeeting, with mean 34.59\% and sample standard deviation 1.92.
On AliMeeting the Souden CERs are 32.96\%, 36.70\%, and 34.10\%: seed~0 lies below both converged references, seed~1 above the seed-0 reference, and seed~2 between the two.
Against the seed-0 reference the paired intervals are \(-3.16\) \((-3.45,-2.87)\), \(+0.58\) \((+0.23,+0.93)\), and \(-2.02\) \((-2.29,-1.75)\), and against the seed-0 frozen maximum \(+1.47\) \((+1.16,+1.78)\), \(+5.21\) \((+4.86,+5.56)\), and \(+2.61\) \((+2.27,+2.94)\).
On AISHELL-4 the Souden deviation is several times larger than those of the selectors, and the three seeds fall on both sides of the frozen-maximum range 38.63\%--39.60\%.
On AliMeeting every Souden seed lies above every frozen maximum and every learned selector, so with this recipe the Souden front end does not reach the loudest-microphone copy on that corpus.
These are three runs of one beamformer form and one recipe, so they do not rank mask-based MVDR in general against per-bin selection.

\subsection{Single-factor ablations}
Table~\ref{tab:ablation} changes one factor from the seed-0 selector at 39.01\%.
Pooling the choice over a frame or over the utterance returns the error to the reference-channel region, so in this setup the gain needs a per-bin choice.
A power-domain mix costs 2.3 points, and computing the selection weights directly from the raw log-magnitude without the perceptron, which gives proportional rather than sharp weights, costs 3.7 points.
Temperature 0.5 scores 40.23\%, and temperatures from 0.25 to 2.0 stay inside the six-run range.
Initializing the reference bias at 1, 2, or 3 scores 41.79\%, 40.70\%, and 40.91\% at seed~0 and 42.63\%, 40.56\%, and 40.27\% at seed~1, so five of these six runs lie above the six-run range; the 42.63\% run broke at epoch~32 and is scored from the ten checkpoints before the break.
Initializing it at 5 gives 42.51\%.
Six additions of one magnitude context each, over a short and a long time window, over frequency, over the utterance, as a delta, or over the other microphones, score 40.51\%--41.54\%.
No single change falls below the seed-0 selector in any of the room-size groups of Section~\ref{sec:rooms}.
The rows with phase features and the straight-through one-hot are discussed in Section~\ref{sec:soft}.

\begin{table}[t]
\centering
\caption{One change from the magnitude selector at seed 0 on AISHELL-4 (39.01\% CER). Extra context is the range of six single-feature additions. The last row changes two factors.}
\label{tab:ablation}
\begin{tabular}{lc}
\toprule
Change & CER (\%) \\
\midrule
Phase features restored & 40.19 \\
One microphone per frame & 43.26 \\
One microphone per utterance & 43.03 \\
Straight-through one-hot, learned scores & 44.30 \\
Power-domain mix & 41.26 \\
Raw log-magnitude scores, no perceptron & 42.66 \\
Temperature \(\tau=0.5\) & 40.23 \\
One extra magnitude context & 40.51--41.54 \\
Reference bias initialized at 5 & 42.51 \\
Phase features, bias initialized at 5 & 41.30 \\
\bottomrule
\end{tabular}
\end{table}

\subsection{Analysis of the learned selection weights}
\label{sec:weights}
\begin{figure*}[t]
\centering
\includegraphics[width=\textwidth]{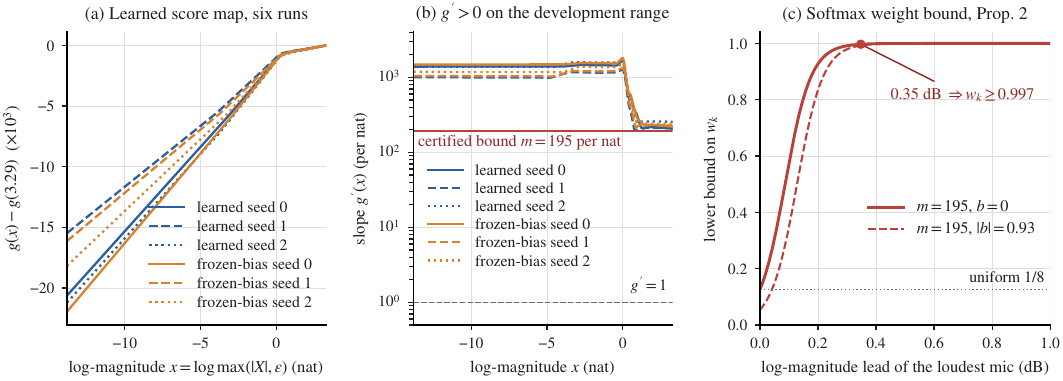}
\caption{Mechanism of the collapse. (a)~Learned score map \(g\) of the six AISHELL-4 ten-checkpoint averages on the development log-magnitude range \([\log 10^{-6},\,3.29]\), shifted so that every curve ends at zero. Blue: learned reference bias; orange: bias frozen at zero. (b)~Its derivative, computed by automatic differentiation at 20{,}001 grid points. Every sample is positive, and the smallest value over all six networks is 195 per nat, reached at the largest magnitudes. (c)~The weight lower bound of Proposition~\ref{prop:soft} as a function of the log-magnitude lead of the loudest microphone, at the smallest measured slope, without and with the largest learned bias magnitude. With \(b=0\), a lead of 0.35~dB forces \(w_k\ge 0.997\); with \(|b|=0.93\) the bound is 0.993.}
\label{fig:theory}
\end{figure*}

We first check the conditions of Section~\ref{sec:theory} on AISHELL-4.
On the development set the log-magnitude range is \(I=[\log 10^{-6},\,3.29]\), whose upper end is the largest value over all 999 development utterances.
On that interval the derivative of each of the six averaged networks was evaluated at 20{,}001 uniformly spaced points, about \(8.6\times 10^{-4}\) nat apart (Fig.~\ref{fig:theory}(b)).
Every sample is positive.
The six minima are 195--244 per nat, the six means are 905--1283, and the six maxima are 1271--1820.
Below \(x=0\) every slope exceeds 984 per nat; the slope drops near \(x=0\), and each network reaches its minimum between \(x=0.8\) and the upper end 3.29, on the largest magnitudes.
Sampling alone cannot exclude a dip narrower than the grid spacing, so we apply the certificate \eqref{eq:cert} with the exact supremum of \(|\mathrm{GELU}''|\) over each cell and each hidden unit.
On the 20{,}001-point grid of \(I\) the certified lower bound is 195.0 per nat over the six networks, within 0.1 of the smallest sampled slope, and on the wider interval \([-14,\,8]\) with 200{,}001 points it is 193.2.
Each of the six networks is therefore strictly increasing on the whole of \(I\) and of \([-14,\,8]\), not only at the grid points, with \(g'\ge 195\) on \(I\).
The test set was not used to choose \(I\); its largest log-magnitude, with the same STFT, is 3.65, above the upper end of \(I\) but inside \([-14,\,8]\), so every test input also lies on a certified increasing range, with \(g'\ge 193.2\) there.
This is a property of these trained parameters on these intervals; it is not a claim that the perceptron class is monotone, nor that these networks are increasing on the whole real line.
Proposition~\ref{prop:mono} therefore applies directly to the three frozen-bias networks.
The ten-checkpoint averages of the three learned-bias runs, the same parameters on which the slopes were measured, have \(b=-0.926\), \(-0.164\), and \(-0.433\).
With \(|b|\le 0.93\) and \(m\ge 195\), the band \(|b|/m\) in which a bias can reorder the winner is at most \(0.0048\) nat, about 0.04~dB.
A reordered bin must have its two loudest microphones inside that band, and on the development set the two loudest are within 0.0048~nat of each other on 0.024 of the bins, so the learned bias can change the winner on at most that fraction.

Table~\ref{tab:bound} and Fig.~\ref{fig:theory}(c) insert the certified slope bound \(m=195\) into \eqref{eq:wbound2}.
With \(b=0\) and this slope bound, the bound guarantees \(w_k\ge 0.997\) only when the lead is at least about 0.347~dB, and a 2~dB lead makes the bound indistinguishable from one.
With the largest learned bias, \(|b|=0.93\), the 0.04~nat row still gives \(\Delta\ge 6.87\) and \(w_k\ge 0.993\).
The bins that can still mix several microphones are therefore those whose lead is a small fraction of a decibel.
On all 999 development utterances the lead is below 0.01, 0.02, and 0.04~nat on 0.050, 0.097, and 0.186 of the bins, so with \(b=0\) the certified bound gives \(w_k\ge 0.997\) on the other 0.814 of bins and only about one half or less on 0.050.
Averaged over the bins, the bound therefore guarantees a largest weight of at least about 0.92.
The measured average, 0.996--0.997, is higher, as expected: the bound uses the smallest slope, which is reached only at the largest magnitudes, while the mean slopes are 905--1283 per nat.
A bin whose lead is below 2~dB is not thereby a hard copy: the interval also contains leads whose bound is only 0.501.

\begin{table}[t]
\centering
\caption{Weight lower bound \eqref{eq:wbound2} at the certified slope bound on AISHELL-4, \(m=195\) per nat, with \(b=0\) and \(C=8\). The lead in decibels is \(20\log_{10}e^{\eta}\).}
\label{tab:bound}
\begin{tabular}{rrrl}
\toprule
Lead \(\eta\) (nat) & Lead (dB) & Score gap \(m\eta\) & \(w_k\ge\) \\
\midrule
0.010 & 0.087 & 1.95 & 0.501 \\
0.020 & 0.174 & 3.90 & 0.876 \\
0.040 & 0.347 & 7.80 & 0.997 \\
0.2303 & 2.000 & 44.9 & \(1-2\times 10^{-19}\) \\
\bottomrule
\end{tabular}
\end{table}

The measured weights match this picture.
With the reference bias initialized at zero, the magnitude scorer does not remain a soft mix on either corpus.
On 24 AISHELL-4 development utterances (3{,}290{,}114 bins), the six ten-checkpoint averages have average weight entropy 0.006--0.009, against \(\ln 8=2.08\), and an average largest weight of 0.996--0.997.
With \(\rho=0.003\) and \(C=8\), the entropy cap of Section~\ref{sec:theory} is about 0.026~nat, and these averages lie below it.
That is consistent with typical leads larger than the 0.04~nat row, but because it is an average over bins it does not assert the same lead at every bin.
On those utterances the six networks select the same microphone on 0.9995 of the bins.
On all 999 development utterances (128{,}543{,}433 bins), the seed-0 average agrees with the loudest microphone on 0.9995 of bins, and a microphone other than channel~0 is chosen on 0.827 of them.
The two 0.9995 figures are different measurements: one is agreement among six networks on 24 utterances, the other agreement of one network with the loudest microphone on the full development set.
The eight selection shares run from 0.106 to 0.173, and the most frequent choice is channel~0.
This close agreement of the choices does not carry over to the character error: the matched-seed differences between the learned selector and the frozen maximum in Section~\ref{sec:main} still change sign.

To see when \(g\) becomes increasing, we retrained the seed-0 AISHELL-4 configuration for ten epochs and kept every epoch checkpoint; its first-epoch validation accuracy matches the original run, 0.227.
Table~\ref{tab:dyn} traces the score map on the development range and the weights on 24 development utterances.
In the first two epochs \(g\) is slightly decreasing, so its argmax is the quietest microphone, but the weights differ from uniform by less than 0.007.
At epoch~3 the slope is positive on 0.79 of the grid and the argmax already agrees with the loudest microphone on 0.875 of bins, while the entropy is still 2.079 and the largest weight 0.13: the order is in place before any selection happens.
The scale then grows.
The mean slope rises from 0.3 at epoch~4 to 11.6 at epoch~10, when \(g\) is increasing on the whole grid, and to 1206 in the final average.
Over the same steps the entropy falls from 2.05 to 0.60 and then to 0.007.
The collapse has two stages: an early choice of direction, at a validation accuracy near 0.31, and a long sharpening of that direction.
Why the gradient through the recognizer picks the increasing direction is left open; the trace shows only that it does so early and that the direction does not reverse within the ten traced epochs.

\begin{table}[t]
\centering
\caption{Training trace of the seed-0 selector on AISHELL-4 (retrained for ten epochs; selected epochs shown). \(g'>0\): fraction of the 20{,}001-point development grid with a positive slope; mean \(g'\) in per nat. Weight statistics on 24 development utterances. ``Agree'': fraction of bins on which the argmax of the weights is the loudest microphone. Last row: final ten-checkpoint average of the original 50-epoch run.}
\label{tab:dyn}
\setlength{\tabcolsep}{4pt}
\begin{tabular}{lccccc}
\toprule
Epoch & \(g'>0\) & Mean \(g'\) & Agree & Entropy & Max \(w\) \\
\midrule
1 & 0.00 & \(-0.01\) & 0.000 & 2.079 & 0.126 \\
2 & 0.00 & \(-0.06\) & 0.000 & 2.079 & 0.132 \\
3 & 0.79 & 0.01 & 0.875 & 2.079 & 0.130 \\
4 & 0.81 & 0.30 & 0.958 & 2.050 & 0.166 \\
6 & 0.84 & 1.58 & 0.979 & 1.751 & 0.318 \\
8 & 0.91 & 4.55 & 0.982 & 1.172 & 0.548 \\
10 & 1.00 & 11.6 & 0.989 & 0.595 & 0.765 \\
50 (avg.) & 1.00 & 1206 & 0.9995 & 0.007 & 0.997 \\
\bottomrule
\end{tabular}
\end{table}

We measure the same quantities on AliMeeting, on the log-magnitude range of that corpus.
There the selector input \(x\) of \eqref{eq:x} lies in \([\log 10^{-6},\,5.05]\) on every bin of the training and development sets, \(1.04\times 10^{11}\) bins in all.
The upper end is above the 3.29 of AISHELL-4, so the slope check uses this interval, and \(1.8\times 10^{-5}\) of the bins sit at the floor.
The mechanism sample takes every 24th utterance of the 4{,}879-utterance development set and keeps the first 200 of them, 18{,}401{,}457 bins.
On that sample the ten-checkpoint averages of the three learned seeds agree with the loudest microphone on all but \(4.2\times 10^{-6}\), \(1.6\times 10^{-5}\), and \(9.8\times 10^{-6}\) of the bins.
Their average entropies are 0.0008, 0.0009, and 0.0008, also below the 0.026~nat cap, and their average largest weights are 0.9997, 0.9996, and 0.9997.
On \([\log 10^{-6},\,5.05]\) the derivative of each averaged score map is positive at all 20{,}001 sampled points, with minima 1619, 2270, and 2307 per nat, and the certificate \eqref{eq:cert} on the same grid gives \(m=1618\), 2270, and 2306 on the whole interval.
The three frozen-bias networks on AliMeeting, to which Proposition~\ref{prop:mono} applies directly, are certified on the same interval with \(m=1780\), 2075, and 2128.
The learned reference biases are \(b=-0.058\), \(-0.221\), and \(-0.153\).
With those slopes the bias can reorder only bins in which channel~0 and the loudest other microphone differ by less than \(|b|/m=3.6\times 10^{-5}\), \(9.7\times 10^{-5}\), and \(6.6\times 10^{-5}\)~nat, that is 0.0003, 0.0008, and 0.0006~dB; outside that band the argmax is the loudest microphone, as Proposition~\ref{prop:mono} states for \(b=0\).
For channels 0 to 7 in order, the microphone with the largest weight is that channel on 0.149, 0.122, 0.125, 0.126, 0.134, 0.121, 0.124, and 0.101 of those bins.
The three seeds agree at this precision, and channel~0 is the most frequent, as it is on AISHELL-4.
The shares are those of the loudest microphone, because each selector differs from it on at most \(1.6\times 10^{-5}\) of the bins.
The mean weight on channel~0 is 0.149, which matches that selection share only because the weights are near one-hot.
On both corpora, joint training therefore concentrates the selection weights on the loudest microphone of the bin.

No single fixed channel reproduces the per-bin choice: on AISHELL-4 no microphone takes more than 0.173 of the bins, and channel~0, the most frequent choice, is also the best fixed channel.
The choice also changes quickly.
On the AISHELL-4 development set the loudest and second-loudest microphones differ by less than 2~dB on 0.694 of bins, and the choice changes on 0.79 of pairs of adjacent frames and on 0.56 of pairs of adjacent frequency bins.
Leads of at least 6~dB occur on about 0.015 of bins, and between two adjacent bins that both have such a lead the choice changes on only 0.009.

\subsection{Effect of soft weights and phase features}
\label{sec:soft}
Table~\ref{tab:causal} lists the AISHELL-4 controls; all use the ten-checkpoint average.
Replacing the converged soft weights of an already trained selector by the one-hot vector on the loudest microphone, with the recognizer unchanged, scores 39.04\%, 40.49\%, and 38.88\% on the checkpoints whose soft-weight scores are 39.01\%, 40.51\%, and 38.87\%.
The error counts move by \(+29\), \(-21\), and \(+19\) out of 102{,}668 characters.
This is consistent with Proposition~\ref{prop:soft}: with largest weights of 0.996--0.997 the soft mixture is already close to the copy, and at inference the soft weights add no further gain.
The proposition bounds the spectrum, not the error; the small changes in error are measured, not predicted.
The straight-through one-hot in Table~\ref{tab:ablation} is a different system: its scores are still learned, and its tied initial scores select channel~0, so it is not this frozen copy.

The phase scorer of Section~\ref{sec:mvdr} changes the picture only while the bias pins the front end.
Initializing \(b\) at 5 puts the initial weight on channel~0 at \(e^{5}/(e^{5}+7)\approx 0.955\).
With that initialization the magnitude scorer stays near channel~0 and scores 42.51\%, while the phase scorer scores 41.30\%.
With the bias initialized at zero, adding the phase features raises the CER from 39.01\% to 40.19\%.
On all 999 development utterances that model agrees with the loudest microphone on 0.487 of bins, with average entropy 1.19 and average largest weight 0.51, against 0.006--0.009 and 0.996--0.997 for the magnitude selector on 24 utterances.
Phase moves the selector away from the loudest-microphone rule, and the test error does not improve.

\begin{table}[t]
\centering
\caption{Controls of the loudest-microphone rule on AISHELL-4 (test CER). Hard at inference: learned weights replaced by the one-hot on the loudest microphone. Gate and channel 0 at inference: applied to the three frozen-maximum recognizers. Selection-only pair: seed-0 learned selector, then seed-0 frozen maximum.}
\label{tab:causal}
\begin{tabular}{lcc}
\toprule
System & CER (\%) & Errors \\
\midrule
Frozen maximum, seed 0 & 39.58 & 40{,}636 \\
Learned seed 0, hard at inference & 39.04 & 40{,}081 \\
Learned seed 1, hard at inference & 40.49 & 41{,}571 \\
Frozen-bias seed 0, hard at inference & 38.88 & 39{,}921 \\
2~dB gate, seed 0 & 42.62 & 43{,}752 \\
6~dB gate, seeds 0--2 & 43.19--44.72 & -- \\
12~dB gate, seed 0 & 44.61 & 45{,}804 \\
Channel 0 at inference, seeds 0--2 & 43.20--44.60 & -- \\
All channels \(\times 4\), seed 0 & 41.61 & 42{,}725 \\
Channel 0 \(\times 4\), seed 0 & 44.90 & 46{,}099 \\
Selection-only channel 0 \(\times 4\) & 40.99, 41.78 & -- \\
\bottomrule
\end{tabular}
\end{table}

\subsection{Bin-level localization of the gain}
The margin gate of Section~\ref{sec:mvdr} asks which leads matter (Fig.~\ref{fig:results}(b)).
On seed~0, a 2~dB gate scores 42.62\%, against 39.58\% with no gate and 43.62\% for the reference channel.
A 6~dB gate scores 44.72\%, 44.12\%, and 43.19\% on the three seeds, with mean 44.01\% and sample standard deviation 0.77.
Copying channel~0 at every bin scores 44.60\%, 44.29\%, and 43.20\%, with mean 44.03\% and sample standard deviation 0.74, and on seed~0 it is 12 errors from the 12~dB gate.
These recognizers were trained without a gate; their 6~dB and channel-0 means sit 0.4 points above the recognizer trained on channel~0, and seed~0 about one point above it.

A 6~dB gate keeps the loudest-microphone copy on only about 0.015 of bins and, on these already trained recognizers, loses the improvement over a fixed channel.
Most of the bins it replaces have leads below 2~dB.
Those bins, 0.694 of the development bins, are the ones the 2~dB gate replaces, and that gate alone already gives up about three quarters of the seed-0 gain, 3.04 of 4.04 points.
For these recognizers, therefore, most of the gain that the gate removes sits in bins whose two strongest microphones are within 2~dB of each other, where channel~0 can still be several decibels below the maximum.
The gate does not separate the selection of a microphone from the level of the copy on those bins, and it changes the input of a recognizer trained without the gate.

\subsection{Utterance-level lead and the gain}
If the selector helped by finding, for each utterance, a microphone that is better than channel~0 overall, its gain should grow with how much louder that microphone is.
For each of the 4{,}224 test utterances we compute, with the recognizer STFT, the broadband lead \(10\log_{10}(\max_c E_c/E_0)\), where \(E_c\) is the total STFT power of microphone \(c\).
Its median is 0.38~dB and its 95th percentile 1.13~dB: overall, no microphone is much louder than channel~0.
Per bin the picture is different.
Averaged over the bins of an utterance, \(20\log_{10}(\max_c|X_c|/|X_0|)\) has median 5.38~dB, and a microphone other than channel~0 is the loudest on a median 0.867 of bins.
The per-bin maximum is thus several decibels above channel~0 in almost every utterance, even when the eight microphones receive nearly the same total power.

Table~\ref{tab:perutt} splits the test set into quartiles of the broadband lead.
The error falls from the reference channel to the frozen maximum by 3.98--4.99 points in every quartile, and by 3.78--4.69 for the learned selector; here each is the average error count of its three seeds.
The difference between the top and the bottom quartile is \(+0.60\) points for the frozen maximum, with a 95\% utterance-bootstrap interval of \(-0.27\) to \(+1.41\) (2{,}000 draws).
Over utterances with at least five characters, the Spearman correlation between the per-character gain and the broadband lead is 0.013 (\(p=0.40\)), and within each room it lies between \(-0.02\) and \(0.05\).
The improvement does not show a systematic increase with the broadband lead, so it is not primarily the result of selecting a microphone that is louder than channel~0 over the whole utterance.
The quartiles are not balanced in room size, and the error level differs between them for every system, so only the differences within a quartile are compared.

\begin{table}[t]
\centering
\caption{AISHELL-4 test CER (\%) by quartile of the broadband lead of the loudest microphone over channel~0. Selector columns average the error counts of three seeds. Gain: reference minus frozen maximum.}
\label{tab:perutt}
\setlength{\tabcolsep}{4pt}
\begin{tabular}{lccccc}
\toprule
Quartile & Lead (dB) & Ref. & Frozen max & Learned & Gain \\
\midrule
Q1 & 0.00--0.15 & 48.32 & 43.93 & 44.31 & 4.39 \\
Q2 & 0.15--0.38 & 41.57 & 37.60 & 37.80 & 3.98 \\
Q3 & 0.38--0.66 & 39.93 & 35.92 & 35.96 & 4.01 \\
Q4 & 0.66--3.08 & 44.67 & 39.68 & 39.98 & 4.99 \\
\bottomrule
\end{tabular}
\end{table}

\subsection{Selection and level effects of a channel gain}
A gain of four separates level from selection (Fig.~\ref{fig:results}(c)).
Multiplying every channel by four leaves the selected microphone unchanged on the development set in this run, and still moves the seed-0 selector from 39.01\% to 41.61\% through the level of the copy.
That invariance is an observation for this learned-bias selector; Proposition~\ref{prop:gain} guarantees it only when \(b=0\).
Multiplying only the channel-0 spectrum by four moves it to 44.90\%.
By Proposition~\ref{prop:gain}, a microphone boosted by 12~dB wins every bin in which it is within 12~dB of the maximum.
The two strongest microphones are within 2~dB of each other on 0.694 of development bins, so a gain of four on the second-strongest microphone of a bin would make it the winner on at least those bins.
For a fixed microphone such as channel~0 the coverage is a different quantity, and we measure it directly.
On the development set the channel-0 gain changes the loudest microphone on 0.724 of bins, and channel~0 is then taken on 0.898 of bins instead of 0.173; over the eight possible boosted microphones the changed fraction is 0.72--0.77.
Applying the same 12~dB shift only to the magnitudes that enter the choice, and copying the unscaled spectrum, scores 40.99\% on the same selector and 41.78\% on the seed-0 frozen maximum.
Because the learned map is certified to be increasing, the learned selector under this selection-only gain picks the same microphone as the shifted argmax, except where the learned reference bias can reorder a near tie.
For this seed and this gain, 1.98 of the 5.89 points come from the changed microphone and 3.91 from the copied level.
The \([-14,8]\) check of Section~\ref{sec:weights} covers the development and test ranges shifted by 12~dB, whose upper end is \(3.65+\ln 4\approx 5.04\), so the gained inputs stay on the certified increasing range.

\subsection{Error analysis by room size}
\label{sec:rooms}
By the room-size prefix of the utterance identifier, the AISHELL-4 test set has 2{,}403 small-room utterances (54{,}934 characters), 317 medium-room utterances (10{,}371), and 1{,}504 large-room utterances (37{,}363).
The seed-0 selector scores 33.26\%, 38.22\%, and 47.69\% on those sets, and the reference channel 36.83\%, 44.61\%, and 53.33\% (Fig.~\ref{fig:results}(d)).
The selector helps in every room, and the error remains highest in large rooms for both systems.
On the 4{,}179 utterances that contain one speaker over the segment, the large-room CER is 46.67\% and the small-room CER is 32.93\%, so overlap inside the segment does not account for the gap.
On the development set the selector behaves alike in every room: channel~0 takes 0.144, 0.189, and 0.163 of the bins in large, medium, and small rooms, and the choice changes on 0.804, 0.786, and 0.796 of adjacent frame pairs.
The large-room error nevertheless stays higher; reverberation, distance, and noise remain open explanations.

\subsection{Limitations}
\label{sec:limits}
Both corpora are Mandarin meeting recordings from eight-microphone tabletop arrays, so the collapse is shown for this kind of array and not for other geometries, microphone counts, or languages.
All front ends share one recognizer and one recipe, and the score sees a single log-magnitude per microphone; richer inputs were tried only as the phase scorer, which moved away from the loudest-microphone rule, and the six context additions of Table~\ref{tab:ablation}, and neither lowered the error below the seed-0 selector.
On AISHELL-4 the reference channel, the other fixed channels, the random and log-Mel maximum rules, and every single-factor change are single runs, and the paired bootstrap intervals describe test-set uncertainty for fixed models, not variation across training seeds.
The hard replacement, the margin gate, and the gains are applied at inference to recognizers trained without them, so they measure how those recognizers respond to a changed input, not what a recognizer trained with the change would reach.
The training trace covers one seed for ten epochs.
The beamforming comparison uses one Souden recipe with three seeds per corpus, and one AliMeeting reference seed did not converge.

\section{Conclusion}
In this paper, we studied what a learnable per-bin microphone weighting becomes when it is trained jointly with an end-to-end multi-channel recognizer, and compared it with fixed per-bin rules trained from scratch on AISHELL-4 and AliMeeting.
On both corpora the trained score maps are certified to be strictly increasing on the observed log-magnitude range, and the soft selection collapses to a copy of the loudest microphone in each bin, that is, to cross-channel max pooling of the STFT magnitude; with zero reference bias, a lead of 0.35~dB already forces a selection weight above 0.997.
A frozen copy of the maximum with no score network falls in the same error range as the learned weighting, both sit several points below a fixed reference channel, and the matched gap between them changes sign across seeds.
The gain is a per-bin effect: it does not grow with how much louder one microphone is over a whole utterance, and the second-largest magnitude and the across-microphone mean keep most of it, so it is not uniquely attributable to selecting the single loudest microphone.
Matched Souden MVDR runs are reported as context, not as a ranking of beamforming against selection.
Why training finds an increasing score is left open; the training trace shows that it does so early, not that every run must.

\bibliographystyle{IEEEtran}
\bibliography{IEEEabrv,pbmsc_reference}

\end{document}